\documentclass[aps,pre,amsmath,amssymb,twocolumn,longbibliography, groupedaddress]{revtex4-2}

\usepackage{hyperref}
\usepackage{graphicx}
\usepackage{xcolor}
\usepackage[normalem]{ulem}

\DeclareMathOperator*{\argmax}{argmax}

\usepackage[capitalize]{cleveref}

\begin{document}

\title{How coarse graining hides irreversibility, and how to recover it}

\author{Diego Rengifo}
\author{Jan Meibohm}
\author{Sabine H. L. Klapp}
\affiliation{Division of Theoretical Physics, Institute for Physics and Astronomy, Technische Universität Berlin, Hardenbergstraße 36, 10623 Berlin, Germany}

\date{\today}

\begin{abstract}
We study how spatial coarse graining affects the dynamics and thermodynamics of an overdamped Brownian particle. For a tilted multi-well potential, we show that  coarse graining by direct counting of transitions accurately reproduces the dynamics of the well probabilities. When the barriers are low or the observation interval is short, however, it yields incorrect results for thermodynamic properties. We trace this failure to rapid \emph{recrossings} of the boundaries between states, whose number grows without bound as the observation interval is reduced. They add nearly equal numbers of forward and backward transitions and thereby hide the irreversibility of the process. We introduce a Poisson filter that records a boundary crossing only after the particle has stayed within a new state for a random filter time, thus removing most recrossing events. Unlike direct counting, the Poisson filter is robust to the choice of the observation interval. We calibrate the mean filter time so that the coarse-grained heat matches the continuous heat at long times. We go on to show that the optimal filter time is set by two time scales of the system: the relaxation time within a well and the mean escape time, combined through an exponent that depends on the potential tilt and the system size, but only weakly on the barrier height. Without further adjustment, the calibrated filter then reproduces the well probabilities and, qualitatively, the change of sign of the medium entropy, which direct counting misses.

\end{abstract}

\maketitle

\section{\label{sec:intro}Introduction}

The study of macroscopic nonequilibrium phenomena, ranging from atmospheric
processes to complex living systems, is rooted in the underlying
microscopic dynamics~\cite{seifert2012stochastic,schilling2022coarse}. Rigorously connecting the micro
and macro scales requires deriving macroscopic nonequilibrium phenomena
directly from the underlying microscopic evolution. An essential ingredient in
this procedure is coarse graining, which combines many fast or unobservable
degrees of freedom into a smaller set of effective states. This reduction is
of fundamental importance for describing the results of experiments, where most often only a limited subset
of states is accessible. Typical examples of coarse graining appear in single-molecule biology~\cite{makarov2015single,godec2023challenges},
the observation of protein conformational states~\cite{blom2024milestoning,chodera2014markov}, and the self-aggregation of colloidal particles~\cite{navas2024discrete}.

\begin{figure}
    \centering
    \includegraphics[width=\linewidth]{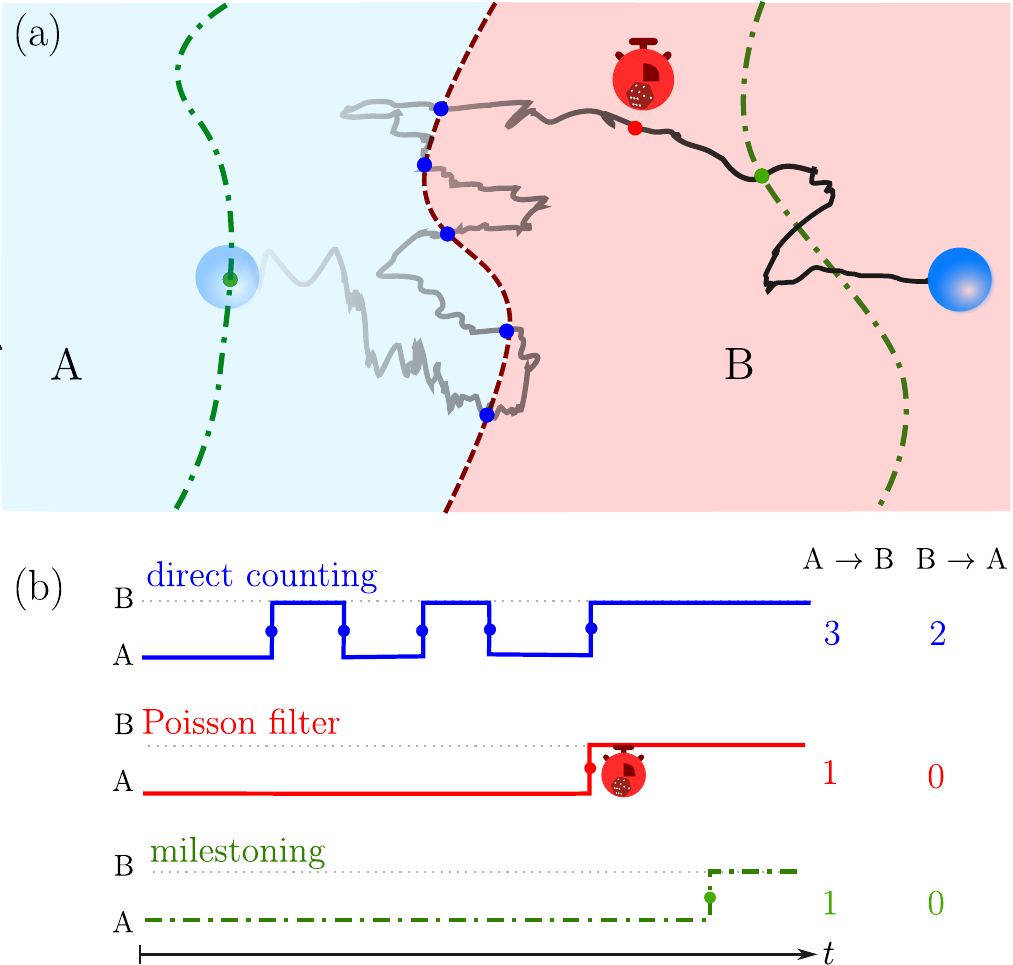}
    \caption{Schematic of a diffusive trajectory crossing the boundary between two
    regions, A and B, and of the different ways of counting its transitions.
    (a) Regions A and B are coarse-grained states separated by a state boundary (red dashed line). The black curve, which darkens with time, starts in A, crosses the boundary five times (blue dots), and ends in B. Direct counting records each crossing as a transition. The Poisson filter, in contrast, records a transition only if the particle remains in B for a random waiting time (red dot and clock). The green dash-dotted lines are milestones; milestoning records a transition only when the particle reaches a milestone different from
    the last one visited (green dot). (b) Coarse-grained state assigned by each rule along this trajectory, with the number of transitions recorded in each direction.
    }

    \label{fig:coarse_graining_rules}

\end{figure}

At the level of the dynamics, the coarse graining of states typically aims at
developing suitable, simplified large-scale descriptions of the time evolution
of the system. Coarse graining a continuous system into a discrete model requires two separate choices. The first is how to define the states: the standard scheme, known as \emph{lumping}, assigns each continuous (microstate) configuration to a discrete (mesoscopic) state according to the region of space it occupies~\cite{kemeny1960finite,buchete2008coarse,prinz2011markov}. The second choice is how to count transitions between these states. The simplest one, which we call \emph{direct counting}, records a transition at every boundary crossing. This is shown schematically in \cref{fig:coarse_graining_rules}(a): the trajectory (black line) of the particle (bullet) crosses the boundary (red dashed line) between the regions A (blue) and B (red) five times (blue dots), and direct counting records three transitions from A to B and two from B to A [\cref{fig:coarse_graining_rules}(b)]. Direct counting often works well for developing coarse-grained Markovian descriptions of continuous dynamics~\cite{hartich2021emergent,hartich2023violation,schwarz2026milestoning}.

So-called \emph{milestoning} provides another popular method for developing such Markovian coarse-grained descriptions~\cite{schutte2011markov}. In the presence of a time-scale separation between fast relaxation within each coarse-grained state and slow transitions between states, milestoning provides an accurate and computationally efficient tool for studying rare-event kinetics in atomistic biomolecular simulations~\cite{elber2020milestoning}. Milestoning defines selected points or surfaces, called milestones, along the paths that connect states. A transition is recorded only when the trajectory reaches a neighboring milestone~\cite{faradjian2004computing,berezhkovskii2019committors}. In \cref{fig:coarse_graining_rules}(a), two milestones are illustrated as green dash-dotted lines. The trajectory starts at milestone A and is recorded in B only when it reaches the milestone in B (green dot) \emph{for the first time}. That is, regardless of the number of previous boundary crossings, milestoning records a single transition from A to B [\cref{fig:coarse_graining_rules}(b)]. 

In addition to a simplified description of the dynamics, the advent of stochastic thermodynamics~\cite{sekimoto_langevin_1998,seifert2012stochastic} has raised interest in coarse-graining procedures that also provide adequate representations of thermodynamic observables~\cite{esposito2012stochastic,
rahav2007fluctuation,roldan2010estimating}. In particular, any thermodynamically consistent coarse-grained description requires an adequate description of the entropy production, which quantifies the irreversibility of the process. Set by the asymmetry between the forward and backward transition rates connecting two states, the  total entropy production is constrained to be non-negative by the second law of thermodynamics. However, coarse-graining procedures typically underestimate the total entropy production~\cite{esposito2012stochastic,dieball2024perspective}, because they disregard degrees of freedom that contribute to the total dissipation. Recent works~\cite{hartich2021emergent,hartich2023violation,schwarz2026milestoning} have shown that at least for nonequilibrium steady states, \emph{milestoning} in combination with a semi-Markov framework for the waiting times between transitions provides an accurate representation of the total dissipation.

The present study asks how coarse graining affects the heat exchanged with the bath, or equivalently, the bath entropy change. We show that poorly chosen coarse-graining schemes and weak time-scale separation can produce spurious additional transitions between coarse-grained states that we call ``recrossings''. For overdamped diffusions, the number of these recrossings has no finite limit. Instead, a trajectory that crosses a dividing surface recrosses it infinitely often immediately afterwards, so the number of recorded transitions grows without bound as the observation interval is reduced~\cite{singer2005brownian}. Such recrossings have only a minor impact on the coarse-grained dynamics~\cite{hartich2023violation}, but they severely corrupt certain coarse-grained thermodynamic observables~\cite{hartich2023violation,dieball2024perspective}. The reason is that recrossings spuriously make the forward and backward transition counts comparable at small observation intervals, which drives the coarse-grained entropy production toward zero irrespective of the true dissipation.

To recover the irreversibility, we propose here an intermediate approach between direct counting and milestoning based on a Poisson filter that cuts out transitions on time scales shorter than a random filter time. \Cref{fig:coarse_graining_rules}(a) illustrates the filtering approach. When the trajectory enters B, a random waiting time is drawn (clock). The crossing is recorded only if the particle is still in B when this time has passed (red dot); otherwise, it is discarded. For a long enough filter time, the filter thus records a single transition from A to B [\cref{fig:coarse_graining_rules}(b)]. In other contexts, the negative effect of recrossing events has been mitigated by discarding them in post-processing~\cite{nagel2019dynamical} or by retaining memory of preceding transitions~\cite{buchete2008coarse,hawk2011milestoning}. The current approach requires no internal time-keeping and keeps memory only of the time of the last boundary crossing.

We show that for a suitable choice of the mean filter time, the Poisson-filter approach accurately captures both the dynamics and the thermodynamics of the system. The optimal value for the mean filter time is obtained by calibrating the coarse-grained medium entropy against the continuous heat at long times. This optimal filter time depends on the relaxation time within a well and the mean escape time from it, combined through an exponent that depends on the potential tilt and the system size, but only weakly on the barrier height. With a calibrated filter time, the Poisson-filter approach provides a more accurate coarse-grained thermodynamics than both direct counting and Markovian milestoning, and it works even at weak time-scale separation.

The paper is organized as follows. \Cref{sec:framework}~introduces the model and the three transition rules. \Cref{sec:breakdown}~shows that barrier recrossings make direct counting underestimate the heat. \Cref{sec:filter_rule}~calibrates the filter time and compares the three rules in their dynamics and thermodynamics. \Cref{sec:benchmark}~follows the calibration as the system grows, up to the infinite system with exact entropy production. \Cref{sec:discussion}~discusses the results and draws conclusions.

\section{Model and coarse-graining framework}
\label{sec:framework}

\subsection{Continuous model}
We start by describing the dynamics and thermodynamics of the continuous model we wish to coarse-grain.

\paragraph{Overdamped dynamics.}
We assume overdamped Langevin dynamics for the particle position $\boldsymbol{x}(t)\in\mathbb{R}^d$~\cite{risken_fokkerplanck_1996,gardiner_handbook_2004},
\begin{equation}\label{eq:overdamped_dynamics}
    \dot{\boldsymbol{x}}(t)
    = -\gamma^{-1}\nabla U(\boldsymbol{x}(t))
    + \sqrt{2D}\,\boldsymbol{\xi}(t).
\end{equation}
Here, $U(\boldsymbol{x})$ is the potential energy, $\gamma$ the friction
coefficient and $D$ the diffusion constant. The latter two are
connected by the Einstein relation $D=k_{\rm B}T/\gamma$, where $k_{\rm B}$ and $T$ denote the Boltzmann constant and the bath temperature, respectively. We write $\beta=(k_{\rm B}T)^{-1}$.
The vector $\boldsymbol{\xi}(t)$ in \cref{eq:overdamped_dynamics} is Gaussian white noise with correlation function
$\langle\xi_a(t)\xi_b(t')\rangle=\delta_{ab}\delta(t-t')$ for
$a,b=1,\ldots,d$. The probability density
$P(\boldsymbol{x},t)$ obeys the Fokker-Planck equation
$\partial_tP=\nabla\cdot[\gamma^{-1}(\nabla U)P+D\nabla P]$~\cite{risken_fokkerplanck_1996}.

\paragraph{Continuous thermodynamics.}
\label{sec:continuous_thermodynamics}
In addition to the continuous dynamics determined by \cref{eq:overdamped_dynamics}, we employ stochastic thermodynamics~\cite{sekimoto_langevin_1998,seifert2012stochastic} to define a set of thermodynamic
quantities. The \emph{system entropy} is given by the Shannon entropy
\begin{equation}\label{eq:system_entropy_cont}
    S^{\rm cont}_{\rm sys}(t)
    = -k_{\rm B}\int P(\boldsymbol{x},t)\ln P(\boldsymbol{x},t)\,d\boldsymbol{x}.
\end{equation}
Using the convention that heat dissipated into the bath is positive, the stochastic heat along
a trajectory is given by $\delta Q=-\nabla U(\boldsymbol{x})\circ d\boldsymbol{x}$~\cite{sekimoto_langevin_1998}, where $\circ$ denotes
the Stratonovich product \cite{gardiner_handbook_2004}. Hence,
\begin{subequations}
\begin{align}\label{eq:heat_cont}
    Q(t)
    &= -\int_0^t\nabla U(\boldsymbol{x}(s))\,\circ\, d\boldsymbol{x}(s)\nonumber\\ &= U(\boldsymbol{x}(0)) - U(\boldsymbol{x}(t))\,,\\
    S^{\rm cont}_{\rm med}(t)&=\frac{\langle Q(t)\rangle}{T},\label{eq:Smed_cont}
\end{align}
\end{subequations}
where $Q$ is the heat transferred to the medium along a single trajectory and
$S^{\rm cont}_{\rm med}$ the corresponding average entropy change of the medium.
All averages are taken with respect to the ensemble of random trajectories.

\subsection{Discrete model}
Our goal is to map the continuous dynamics~[\cref{eq:overdamped_dynamics}] and thermodynamics
onto discrete descriptions by spatial coarse graining. We briefly review these discrete descriptions here.
\paragraph{Discrete dynamics.}
Consider a discrete system with states $i=1,2,\ldots,N+1$ and occupation
probabilities $p_i(t)$, normalized as $\sum_i p_i(t)=1$. Transitions from
state $j$ to state $i$ occur at rates $W_{ij}(t)$, and the $p_i(t)$ obey
the master equation \cite{peliti2021stochastic}
\begin{equation}\label{eq:master_equation}
    \frac{dp_i}{dt}
    = \sum_{j\neq i}
    \left[W_{ij}(t)p_j(t)-W_{ji}(t)p_i(t)\right] = \sum_{j\neq i}J_{ij}(t)\,,
\end{equation}
where we defined the probability current $J_{ij}$ from $j$ to $i$ as
\begin{equation}\label{eq:current}
    J_{ij}(t)=W_{ij}(t)p_j(t)-W_{ji}(t)p_i(t)\,.
\end{equation}
For the analysis of transients, we allow the rates $W_{ij}$ to depend explicitly on time. Although the potential is static, the coarse-grained transition rates between the states $i$ may change during transients, because the distribution within each state is then far from thermal equilibrium. The definition for the coarse-grained states
and the procedure used to estimate the transition rates $W_{ij}$ are given in \cref{sec:coarsegraining}.

\paragraph{Discrete thermodynamics.} We now define thermodynamic observables for discrete-state systems.
The system entropy corresponds to the discrete version of the Shannon entropy \cite{seifert_entropy_2005},
\begin{subequations}\label{eq:entropy_disc}
\begin{equation}\label{eq:system_entropy_disc}
    S_{\rm sys}(t)
    = -k_{\rm B}\sum_i p_i(t)\ln p_i(t),
\end{equation}
and its rate of change can be written as
\begin{equation}\label{eq:system_entropy_rate_disc}
    \dot S_{\rm sys}(t)
    = \frac{k_{\rm B}}{2}\sum_{i\neq j}
    J_{ij}(t)\ln\frac{p_j(t)}{p_i(t)}.
\end{equation}
For the medium entropy $S_{\rm med}$, the rate of change $\dot S_{\rm med}(t)$ is given by the Schnakenberg
formula~\cite{schnakenberg_network_1976}
\begin{equation}\label{eq:medium_entropy_rate_discrete}
    \dot S_{\rm med}(t)
    = \frac{k_{\rm B}}{2}\sum_{i\neq j}
    J_{ij}(t)\ln\frac{W_{ij}(t)}{W_{ji}(t)}\,,
\end{equation}
\end{subequations}
which weights the net probability current $J_{ij}$ between each pair of states by the log-ratio of the rates, $\ln(W_{ij}/W_{ji})$. The latter determines how strongly the transition $j\to i$ is (dis)favored over its reverse $i\to j$.

Consequently, the total entropy production rate $\dot S_{\rm tot}=\dot S_{\rm sys}+\dot S_{\rm med}$ can be expressed as
\begin{equation}\label{eq:total_entropy_rate_discrete}
    \dot S_{\rm tot}(t)
    = \frac{k_{\rm B}}{2}\sum_{i\neq j}
    J_{ij}(t)
    \ln\frac{W_{ij}(t)p_j(t)}{W_{ji}(t)p_i(t)}
    \geq 0\,.
\end{equation}
The inequality in
\cref{eq:total_entropy_rate_discrete} is the ensemble form of the second
law of thermodynamics~\cite{seifert_stochastic_2025}, which restricts the mean total entropy production rate to be
non-negative. This constraint applies to the sum, while $\dot S_{\rm sys}$ and
$\dot S_{\rm med}$ may each have either sign. All thermodynamic quantities introduced here are ensemble averages, which means they are
deterministic once $p_i(t)$ and $W_{ij}(t)$ are specified~\cite{seifert_stochastic_2025}.
\subsection{One-dimensional washboard model}\label{sec:model}
For simplicity, we now restrict the general framework to one spatial dimension, and choose a tilted washboard potential for $U(x)$,
a standard model for diffusion in periodic energy landscapes~\cite{reimann_brownian_2002}.
\begin{figure}
    \includegraphics[width=\columnwidth]{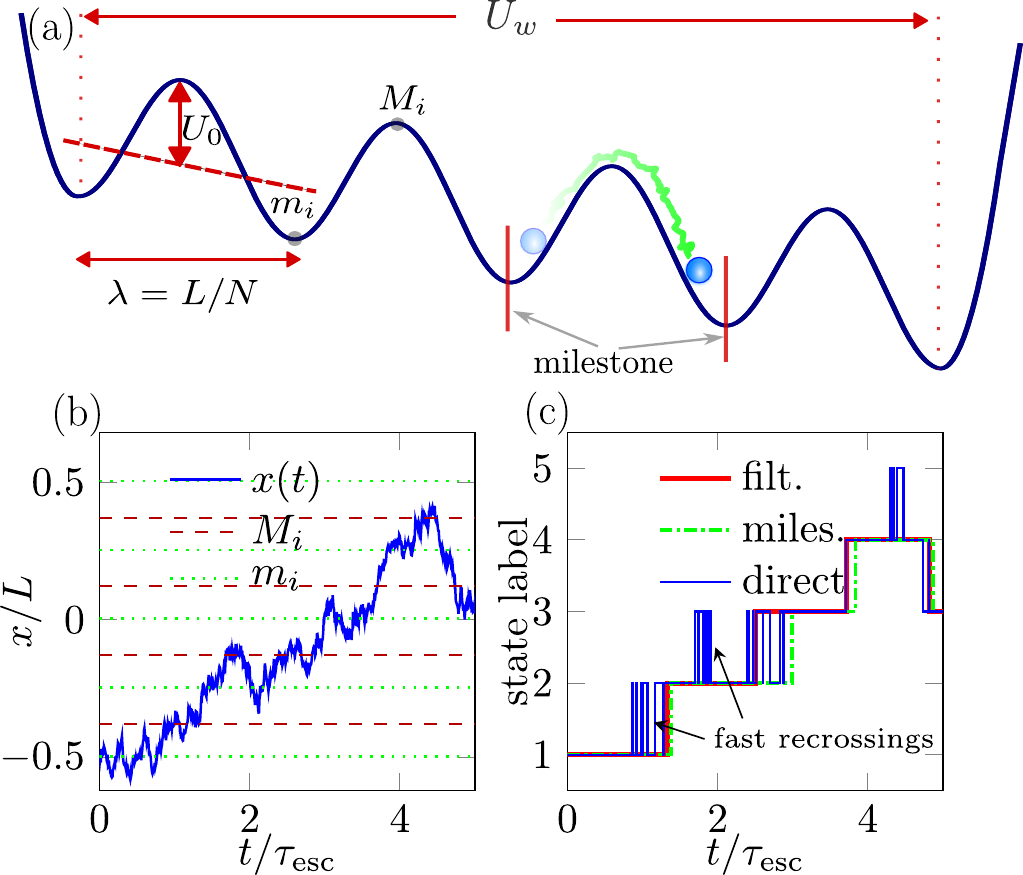}
    \caption{(a) Sketch of the potential for $U_0>0$ and $f<f_c$ ($\alpha<1$),
    with $N+1$ minima $m_i$ separated by $N$ maxima $M_i$.
    (b) A single trajectory $x(t)$ (solid), with dividing surfaces $M_i$
    (dashed) and milestones $m_i$ (dotted). (c) Corresponding state labels
    assigned by direct counting (thin blue), the Poisson filter (thick red)
    and milestoning (dash-dotted green). For (b, c), $U_0=0.5\,k_{\rm B}T$,
    $\alpha=0.1$, $N=4$, and $\tau_F=0.25\,\tau_{\rm esc}$
    (see \cref{sec:filter_rule}).}
    \label{fig:washboard_trayectories_and_counting}
\end{figure}
\paragraph{Potential.} The tilted washboard potential $U(x)$ used in this work is composed of two parts, shown in \cref{fig:washboard_trayectories_and_counting}(a). Within the central region of length $L$, $|x|\le L/2$, $U(x)$ is a tilted cosine with amplitude $U_0$, spatial period $\lambda$, a phase $\phi$, and
driving force (or tilt) $f>0$:
\begin{equation}\label{eq:uw}
    U_w(x) = U_0 \cos\!\left(\tfrac{2\pi}{\lambda}x + \phi\right) - f\,x.
\end{equation}
Outside the central region, the potential is framed by harmonic walls of stiffness $k$,
which join the washboard with continuous $U$ and $U'$. Local minima of $U_w$ exist whenever the tilt $f$ is weaker than the critical
restoring force $f_c=2\pi U_0/\lambda$. Hence, for
$\alpha=f/f_c<1$, the potential exhibits $N+1$ minima $m_i$
($i=1,2,\ldots,N+1$) and $N$ maxima $M_i$ ($i=1,2,\ldots,N$). The minima define local relaxation regions, and the
maxima are the barriers between them. More details on the potential $U(x)$ are given in \cref{app:potential}.

The tilted washboard $U(x)$ combines local relaxation near its minima
with thermal activation across barriers, where the dimensionless barrier height $U_0/(k_{\rm B}T)$ controls the
time-scale separation between these processes. In addition, the limit of an infinite periodic washboard potential (without the confining walls) admits an exact
steady-state result for the mean drift~\cite{risken_fokkerplanck_1996,reimann_brownian_2002}, and hence for the entropy production~\cite{speck2007distribution},
thus providing a benchmark in \cref{sec:benchmark} below.

\paragraph{Time scales.}
Near a minimum $m_i$, the potential can be approximated by a harmonic potential,
$U(x)\approx U(m_i)+\tfrac{\kappa}{2}(x-m_i)^2$, with curvature
$\kappa=4\pi^2U_0\sqrt{1-\alpha^2}/\lambda^2$. This defines the intrawell
relaxation time
\begin{equation}\label{eq:tauH}
    \tau_{\rm rel}=\frac{\gamma}{\kappa}\,,
\end{equation}
the time required for the particle to relax into a well~\cite{derenyi_intrawell_1999}. The second scale is the escape time $\tau_{\rm esc}$, for which we use the mean first-passage time from a minimum $m_i$ in the interior of the washboard to the barrier in the direction of the tilt~\cite{risken_fokkerplanck_1996,gardiner_handbook_2004},
\begin{equation}\label{eq:mfpt}
    \tau_{\rm esc}=\frac{1}{D}\int_{m_i}^{M_i}\!dx\,e^{U(x)/k_{\rm B}T}
    \int_{M_{i-1}}^{x}\!dy\,e^{-U(y)/k_{\rm B}T}\,.
\end{equation}
Because all interior wells are identical, $\tau_{\rm esc}$ does not depend on $i$. For $U_0\gg k_{\rm B}T$, $\tau_{\rm esc}$ becomes the Kramers escape time~\cite{hanggi1990reaction}
\begin{equation}\label{eq:kramers}
    \tau_{\rm esc}\simeq\,2\pi \tau_\text{rel}\,\exp\left(\frac{\Delta U}{k_{\rm B}T}\right)\,, \quad \Delta U = U(M_i)-U(m_i)\,,
\end{equation}
which is exponentially large for $\Delta U\gg k_{\rm B} T$, providing a sharp timescale separation, $\tau_{\rm esc}\gg \tau_\text{rel}$,  in this limit. For the case $\Delta U\sim k_{\rm B} T$ we focus on here, by contrast, $\tau_{\rm esc}$ and $\tau_{\rm rel}$ can be of the same order, $\tau_{\rm esc}\sim \tau_\text{rel}$.
\paragraph{Equilibrium and initial condition.} For long times, the probability density $P(x,t)$ of the process approaches the stationary Boltzmann distribution
\begin{equation}
    \lim_{t\to\infty}P(x,t) = P_{\rm eq}(x)=Z_{\rm eq}^{-1}\exp[-U(x)/k_{\rm B}T]\,,
\end{equation}
where $Z_{\rm eq}$ is the normalization constant.

At time $t=0$, we assume the particle starts in the highest-energy well,
\begin{equation}
    P(x,0)=\delta(x-x_0)\,,
\end{equation}
with $x_0= m_1$, the leftmost minimum of the washboard. This localized distribution is far from equilibrium and relaxes toward $P_{\rm eq}$.

\subsection{Coarse-grained states and transition rules}
\label{sec:coarsegraining}
We map the continuous dynamics onto the discrete model of \cref{eq:master_equation} in two steps. We first define discrete states by combining all positions within an interval into a single coarse-grained state, a procedure called lumping~\cite{kemeny1960finite,esposito2012stochastic,hartich2023violation}. A transition rule then specifies which events along a trajectory are recorded as transitions between these states~\cite{gernert2014waiting}. The rule determines the rates, and thereby the thermodynamic observables through~\cref{eq:entropy_disc}.

\paragraph{States.}
We here assign one state to each well: state $i$ is the region $I_i=(M_{i-1},M_i]$ around the minimum $m_i$, with $M_0=-\infty$ and $M_{N+1}=+\infty$ (for other choices, see, e.g., Ref.~\cite{gernert2014waiting}). The maxima $M_i$ thus act as dividing surfaces between neighboring states [\cref{fig:washboard_trayectories_and_counting}(a)]. The region containing the particle defines the instantaneous state label
\begin{equation}\label{eq:smd}
    s(t)=i\quad\text{for}\quad x(t)\in I_i\,,
\end{equation}
and the continuous dynamics provides the reference probabilities $p_i^{\rm cont}(t)=\int_{I_i}P(x,t)\,dx$.

\paragraph{Transition rates.}
Each transition rule (direct counting, milestoning, and filtering) assigns to every trajectory a label that changes only through recorded transitions. To compute the transition rates from each of these rules, we divide time into observation intervals of length $\Delta t_s$ and observe the ensemble of $N_{\rm tot}$ trajectories at the times $t_n=n\Delta t_s$. Let $n_j(t_{n-1})$ be the number of trajectories with label $j$ at the start of the $n$th observation interval and $n_{i\gets j}(t_n)$ the number of $j\to i$ transitions recorded within it. Once $n_{j}(t_{n-1})$ and $n_{i\gets j}(t_n)$ are measured from one of the rules, the transition rates $W_{ij}$ follow as
\begin{equation}\label{eq:rates}
W_{ij}(t_n)=
\begin{cases}
\dfrac{n_{i\gets j}(t_n)}
{n_j(t_{n-1})\,\Delta t_s},
& i\neq j,\\[10pt]
-\displaystyle\sum_{k\neq i}W_{ki}(t_n)\,,
& i=j,
\end{cases}
\end{equation}
with probabilities $p_i(t_n)=n_i(t_n)/N_{\rm tot}$.
Note that the transition rules differ in how they count transitions, so both the transition rates $W_{ij}$ and the coarse-grained probabilities $p_i(t)$ [\cref{eq:master_equation}] depend on the transition rule. \Cref{eq:rates} is written for direct counting, for which we use no additional label. For the Poisson filter and milestoning, we denote all quantities with an additional superscript F and M, respectively.
\paragraph{Direct counting.}
In direct counting, the label is the instantaneous region $s(t)$ in \cref{eq:smd}, at the observation times $t=t_n$. Every change between consecutive observation times is recorded as a transition, so $p_i(t)$ equals the continuous reference probability $p_i(t)=p_i^{\rm cont}(t)$.
Near a barrier top, the deterministic force is small, and the white-noise term in~\cref{eq:overdamped_dynamics} generates a large number of back and forth crossings of the same dividing surface that we call \emph{recrossings} [\cref{fig:washboard_trayectories_and_counting}(b)], before the particle eventually settles in either neighboring state~\cite{chandler1978statistical}. It is known~\cite{singer2005brownian} that for overdamped dynamics and infinitesimal observation intervals $\Delta t_s\to 0$ the number of such recrossings is \emph{infinite}. This has drastic consequences: direct counting with a finite observation interval $\Delta t_s$ records every recrossing that is resolved at the observation times as a transition [thin blue line in \cref{fig:washboard_trayectories_and_counting}(c)], so the corresponding transition rates $W_{ij}$ in \cref{eq:rates} grow without bound as $\Delta t_s$ becomes small. For $\Delta t_s\ll\tau_{\rm rel}$ and $N_{\rm tot}\gg1$, the counts across $M_i$ can be approximated as~\cite{singer2005brownian}
\begin{equation}\label{eq:direct_counts}
    \frac{n_{i+1\gets i}}{N_{\rm tot}\Delta t_s}
    \sim P(M_i,t)\sqrt{\frac{D}{\pi\Delta t_s}}+\frac{J_{i+1 i}(t)}{2}\,.
\end{equation}
For the reverse transition $i\gets i+1$ the second term in \cref{eq:direct_counts} comes with a negative sign, where
\begin{equation}\label{eq:direct_current}
    J_{i+1 i}(t) \sim \frac{n_{i+1\gets i} - n_{i\gets i+1}}{N_{\rm tot}\Delta t_s}
\end{equation}
is the probability current through $M_i$. The transition counts per unit time in \cref{eq:direct_counts} diverge as $1/\sqrt{\Delta t_s}$ for small $\Delta t_s$. By contrast, their difference, which enters the current in \cref{eq:direct_current} and thus determines the coarse-grained probabilities $p_i(t)$ in \cref{eq:master_equation}, is independent of $\Delta t_s$ for $\Delta t_s\ll\tau_{\rm rel}$. This behavior explains why direct counting provides an accurate representation of the dynamics, while, as we discuss below, failing to reproduce thermodynamic quantities.
\paragraph{Milestoning.}
Milestones are placed at the minima $m_i$ [\cref{fig:washboard_trayectories_and_counting}(a)]~\cite{faradjian2004computing,schutte2011markov}. The instantaneous label is the last milestone visited, i.e.,
\begin{equation}\label{eq:sms}
    s^{\rm M}(t)=\argmax_{i}\, t_i(t)\,,
\end{equation}
where $t_i(t)\le t$ is the last time before $t$ at which the trajectory visited $m_i$. A transition is recorded when the trajectory reaches a milestone different from the last one visited. Milestoning thus records only completed passages between neighboring wells and ignores the recrossings, but its label lags behind the particle during an excursion, so that $p^{\rm M}_i(t)\neq p_i^{\rm cont}(t)$ in general. Note that the present (Markovian) milestoning with the time-local rates in~\cref{eq:rates} differs in general from the thermodynamically consistent, semi-Markov milestoning approaches of Refs.~\cite{hartich2021emergent,blom2024milestoning,schwarz2026milestoning,meyberg2024entropy,deguenther2024fluctuating}.

\paragraph{Poisson filter.}
The Poisson filter approach keeps the states defined by lumping but does not record a crossing immediately. Besides $s(t)$, each trajectory carries a committed label $\hat s(t)$, which enters the probabilities, transition counts and thermodynamic quantities [thick red line in \cref{fig:washboard_trayectories_and_counting}(c)]. When the particle enters a region adjacent to its committed state, $|s-\hat s|=1$, the candidate transition is accepted at the constant rate $1/\tau_F$ for as long as the particle stays there. If the particle returns before acceptance, the candidate is discarded. An excursion of duration $t$ is therefore recorded with probability $1-e^{-t/\tau_F}$. Consequently, short recrossings are rarely recorded, but long stays are recorded almost always [see \cref{fig:coarse_graining_rules}]. A particle that has reached a region two or more states away, $|s-\hat s|\ge2$, must have crossed the intervening region, and the corresponding transition is accepted immediately. This keeps $\hat s$ from falling arbitrarily far behind $s$. For an integration step $dt$, the acceptance probability is thus
\begin{equation}
\label{eq:poisson_accept_complete}
    p_{\rm acc}(dt)=
    \begin{cases}
        1-e^{-dt/\tau_F}, & |s-\hat s|=1,\\[3pt]
        1, & |s-\hat s|\geq2\,.
    \end{cases}
\end{equation}
Each acceptance moves $\hat s$ by one state toward $s$ and records one transition retrospectively to the time at which the candidate started; the change of $\hat s$ is dated back accordingly. For $\tau_F\to0$ at fixed $dt$, the filter reduces to direct counting with $\Delta t_s=dt$, whose counts depend on $dt$ [\cref{eq:direct_counts}]. For $dt\to0$ at fixed $\tau_F$, in contrast, acceptance depends only on the time spent in the neighboring region, which remains finite although the number of recrossings diverges. The filtered rates $W^{\rm F}_{ij}$ therefore converge and, unlike those of direct counting, do not depend on $\Delta t_s$.

This is similar to the \emph{dynamical coring} approach in Ref.~\cite{nagel2019dynamical}, which records a transition only after the trajectory has remained in the new state for a prescribed time. The difference is that the Poisson filter does so with an exponentially distributed residence time. Because the filter's clock is memoryless, the rule can be applied in a single pass over the trajectory, storing only the start time of the current candidate.

With our choice of milestones and dividing surfaces, the Poisson filter does not reduce to milestoning for $\tau_F\to\infty$, although both rules remove short recrossings. The reason is that the Poisson filter is triggered by the dividing surfaces $M_i$, whereas milestoning is triggered by the minima $m_i$. In the limit $\tau_F\to\infty$, every transition of the Poisson filter requires the particle to reach a region two states away from $\hat s$. Against the tilt, such transitions are much rarer than single barrier crossings, so the filter suppresses backward transitions that milestoning would still record.
\paragraph{Reference heat.}
The coarse-grained probabilities $p_i(t)$ depend only on the net currents between states, but the medium entropy $S_{\rm med}$ in \cref{eq:medium_entropy_rate_discrete} is a function of the ratios of the transition rates and is therefore sensitive to the directionality of transitions. As a benchmark for the medium entropy production from the different coarse-graining schemes, we use the continuous heat $S^{\rm cont}_{\rm med}=\langle Q(t)\rangle/T$ in \cref{eq:Smed_cont}, which does not depend on the coarse graining. To interpret our later results, it is convenient to decompose $\langle Q(t)\rangle$ as
\begin{align}\label{eq:heat_split}
\langle Q(t)\rangle
&=\Big[U(x_0)-\sum_i p_i^{\rm cont}(t)\,U(m_i)\Big]\nonumber\\
&\quad-\big\langle U(x(t))-U(m_{s(t)})\big\rangle\,,
\end{align}
where we used that $\langle U(m_{s(t)})\rangle = \sum_i p^{\rm cont}_i(t)\,U(m_i)$.
The two lines of \cref{eq:heat_split} correspond to distinct physical mechanisms. The first line is the heat released by transitions between potential minima. It is never negative, because $x_0$ lies in the well with the highest minimum. The second line is minus the mean energy stored within the wells, and it is never positive.

The decomposition in \cref{eq:heat_split} also provides a strong motivation for using time-dependent transition rates $W_{ij}(t)$ that break local detailed balance~\cite{peliti2021stochastic,esposito2012stochastic} at transient times, for all transition rules. If the distribution within each well were always in local equilibrium, local detailed balance would be satisfied, i.e., $k_{\rm B}T\ln(W_{ij}/W_{ji})=F_j-F_i$, with $F_i=-k_{\rm B}T\ln\int_{I_i}e^{-U(x)/k_{\rm B}T}dx$. All interior wells have the same shape, so $F_j-F_i\approx U(m_j)-U(m_i)$, up to corrections from the two edge wells that are small for large enough $N$. Inserting this into \cref{eq:medium_entropy_rate_discrete} and using \cref{eq:master_equation} gives $T\dot S_{\rm med}\approx-\sum_iU(m_i)\,\dot p_i$, so that $T S_{\rm med}(t)\approx\sum_iU(m_i)\,[p_i(0)-p_i(t)]=U(x_0)-\sum_ip_i(t)U(m_i)$, which is the first line of \cref{eq:heat_split}. This suggests that time-independent rates $W_{ij}$ that obey local detailed balance miss the second line in \cref{eq:heat_split}, associated with the energy stored within the wells. Reproducing the full heat $\langle Q\rangle$ at transient times therefore requires \emph{time-dependent} transition rates whose ratios deviate from local detailed balance, which motivates us to use time-dependent transition rates for all transition rules discussed in this paper.

\section{Breakdown of direct counting}
\label{sec:breakdown}

\subsection{Correct probabilities, incorrect thermodynamics}

We now apply direct counting to coarse grain simulated Langevin trajectories of particles in the confined washboard model and compare the results with the reference quantities from the continuous system.

\begin{figure}
    \centering
    \includegraphics[width=\columnwidth]{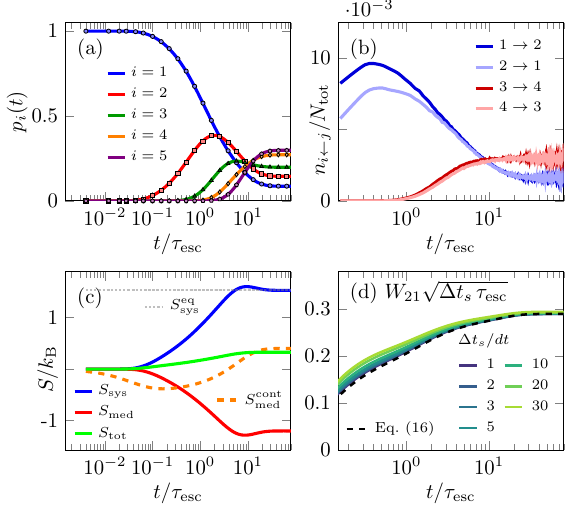}
    \caption{Direct counting. (a) Probabilities from the continuous model
    ($p^{\rm cont}_i$, solid) and direct counting ($p_i$, markers). (b) Forward and backward transition counts between states 1 and 2 (blue) and between states 3 and 4 (red). (c) System, medium, and total entropy, $S_{\rm sys}$, $S_{\rm med}$, and $S_{\rm tot}$, respectively (solid lines). Equilibrium system entropy ($S^{\rm eq}_{\rm sys}$, dotted) and the continuous medium entropy ($S^{\rm cont}_{\rm med}$, orange dashed). (d) Transition rate $W_{21}$ multiplied by $\sqrt{\Delta t_s\tau_{\rm esc}}$ for several $\Delta t_s/dt$, compared with the leading term of \cref{eq:direct_counts} (black dashed). Parameters: $U_0=0.5\,k_{\rm B}T$, $\alpha=0.1$, $N=4$, and $\Delta t_s=10\,dt= 0.03\tau_{\rm rel}$ in (a)--(c).}
    \label{fig:populations}
\end{figure}

\Cref{fig:populations}(a) shows the probabilities $p_i(t)$ computed from the master equation, \cref{eq:master_equation}, using the transition rates $W_{ij}$ with direct counting, compared with the lumped probabilities $p_i^{\rm cont}(t)$ from the continuous model. In both descriptions, the probability first spreads from the initial well over several wells in the tilt direction and then shifts toward the global minimum. \Cref{fig:populations}(b) shows the numbers of forward and backward transitions between neighboring wells per observation interval $\Delta t_s$, relative to $N_{\rm tot}$, as functions of time. Even in the transient, when probability flows down the tilt, the forward counts exceed the backward counts by only about $20\,\%$ at their maximum. Rates obeying local detailed balance would instead give $n_{2\gets1}/n_{1\gets2}=e^{(F_1-F_2)/k_{\rm B}T}\,p_1/p_2\approx8$ at this time. At long times, forward and backward counts coincide for every transition rule, because the net currents must vanish in equilibrium. \Cref{fig:populations}(c) shows the thermodynamic quantities of the relaxation process. While the probability spreads, the system entropy $S_{\rm sys}$ [\cref{eq:system_entropy_disc}] grows, reaches a maximum~\cite{wu_indication_2024}, and eventually settles to its equilibrium value. The continuous reference $S_{\rm med}^{\rm cont}$ [\cref{eq:Smed_cont}] is initially negative, because the spreading ensemble absorbs energy from the bath, and later becomes positive as the system relaxes and releases heat. By \cref{eq:heat_split}, the negative excursion of $S_{\rm med}^{\rm cont}$ is due to the energy stored within the wells. The medium entropy $S_{\rm med}$ obtained by direct counting instead decreases toward a \emph{negative plateau} and misses this change of sign entirely. Hence, naively applying $\langle Q(t)\rangle = T S_\text{med}$ for direct counting would suggest that the system \emph{absorbs} heat from the bath during the relaxation process, although its mean energy decreases, a contradiction caused by the coarse-graining scheme.

Hence, although coarse graining by direct counting adequately reproduces the dynamics of the relaxation process [\cref{fig:populations}(a)], it fails to reproduce the thermodynamic quantities. We now show that the failure of the thermodynamic description is due to large numbers of recrossings resolved at short observation intervals $\Delta t_s$, shown in \cref{fig:washboard_trayectories_and_counting}(c) and quantified by \cref{eq:direct_counts}.

\subsection{Barrier recrossings hide irreversibility}
\label{sec:recrossings}

The connection between recrossings and the failure of the thermodynamics under direct counting can be understood from the transition counts estimated in \cref{eq:direct_counts}. Substituting the measured rates in \cref{eq:rates} into \cref{eq:medium_entropy_rate_discrete} gives, together with a decomposition derived in \cref{app:medium_entropy_with_counting},
\begin{equation}\label{eq:naive_decomp}
     \dot S_{\rm med} = \underbrace{\,\frac{k_{\rm B}}{N_{\rm tot}\,\Delta t_s} \sum_{i>j}\!\left( n_{j\gets i} - n_{i\gets j}\right)\!\ln\!\frac{n_{j\gets i}}{n_{i\gets j}}}_{\dot S_{\rm tot}\ge 0} \;-\; \dot S_{\rm sys} \,.
\end{equation}
The first term on the right-hand side is the coarse-grained total entropy production rate $\dot S_\text{tot}$ and the second is minus the rate of change of the system entropy $\dot S_\text{sys}$ up to corrections of order $\Delta t_s$. Under direct counting with short observation intervals, recrossings make the numbers of forward and backward counts similar, $n_{j\gets i}\approx n_{i\gets j}$
[\cref{fig:populations}(b)], so $\ln(n_{j\gets i}/n_{i\gets j})$ in \cref{eq:naive_decomp} nearly vanishes. With \cref{eq:direct_counts}, the log-ratio of the counts becomes $\ln(n_{i+1\gets i}/n_{i\gets i+1})\sim J_{i+1i}(t)\sqrt{\pi\Delta t_s/D}/P(M_i,t)$, so that for $\Delta t_s\ll \tau_{\rm rel}$, and using \cref{eq:direct_current}
\begin{equation}\label{eq:Stot_direct}
    \dot S_{\rm tot}\sim k_{\rm B}\sqrt{\frac{\pi\Delta t_s}{D}}\,\sum_i\frac{J^2_{i+1i}(t)}{P(M_i,t)}\,,
\end{equation}
vanishes as $\sqrt{\Delta t_s}$. In the limit $\Delta t_s\to0$, direct counting thus hides the irreversibility. Consequently, $S_{\rm med}\to-S_{\rm sys}$, while the coarse-grained probabilities $p_i(t)$, set by the currents, stay exact, which explains why $S_{\rm tot}$ in \cref{fig:populations}(c) is so small and $S_{\rm med}\approx-S_{\rm sys}$ is negative.

In other words, $S_{\rm tot}$ vanishes with the observation interval $\Delta t_s$, whatever the irreversibility of the process. Direct counting simply cannot distinguish the physical directional bias from the much larger number of symmetric recrossings, which grows without bound for $\Delta t_s\to0$. The measured transition rates at different $\Delta t_s$, shown in \cref{fig:populations}(d), confirm this mechanism. Multiplied by $\sqrt{\Delta t_s}$, the transition rates obtained for different $\Delta t_s$ collapse onto \cref{eq:direct_counts} (dashed line). The small residual spread corresponds to the second term, $J_{i+1 i}/2$, in \cref{eq:direct_counts}, which is the only part of the counts that carries the net current.

Turning the argument around, recovering the thermodynamics requires distinguishing short recrossings from actual crossings, after which the particle stays in the neighboring region. With the dividing surfaces fixed, a natural way to make this distinction is by the duration of the excursions.

\section{The Poisson filter and its time-scale calibration}\label{sec:filter_rule}

The Poisson filter of \cref{sec:coarsegraining} implements this idea by delaying the decision of whether the particle has crossed by a random filter time. This section calibrates the mean $\tau_F$ of this filter time and compares the dynamics and thermodynamics of the three transition rules.

\subsection{Choosing the filter time}
\label{sec:choosing_tauF}

\begin{figure}
    \centering
    \includegraphics[width=\columnwidth]
    {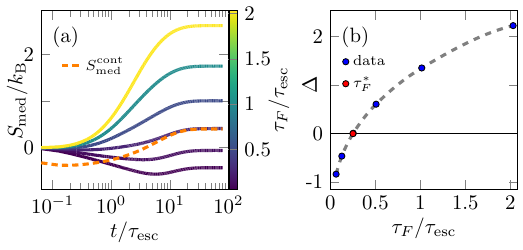}
    \caption{Calibration of the filter time. (a) Medium entropy
    $S_{\rm med}(t)/k_{\rm B}$ obtained with the Poisson filter for several filter
    times (color scale), compared with the continuous reference
    $S_{\rm med}^{\rm cont}/k_{\rm B}=\beta\langle Q\rangle$ (orange dashed
    line). (b) Long-time mismatch $\Delta$
    [\cref{eq:tauF_criterion}] between the filtered medium entropy and the
    continuous heat, as a function of the filter
    time $\tau_F$ (blue circles).
    Red circle: calibrated filter time $\tau_F^\ast=0.25\,\tau_{\rm esc}$, the root of $\Delta$, located by interpolating the data (gray dashed line).
    Parameters: $U_0=0.5\,k_{\rm B}T$ and $\alpha=0.1$, $N=4$.}
    \label{fig:tauF_selection}
\end{figure}

The filter time $\tau_F$ is bounded by the two time scales of the problem. These are the intrawell relaxation time $\tau_{\rm rel}$ [\cref{eq:tauH}] and the escape time $\tau_{\rm esc}$ [\cref{eq:mfpt}]. For $\tau_F\lesssim\tau_{\rm rel}$, a candidate transition is accepted before the particle has relaxed in the new well. Although the filter then regularizes the large $\sim\Delta t_s^{-1/2}$ contribution in~\cref{eq:direct_counts}, it still records recrossings on time scales between $\tau_F$ and $\tau_{\rm rel}$, so that the medium entropy is underestimated. This is seen in~\cref{fig:tauF_selection}(a), which shows $S_{\rm med}$ as a function of time for different filter times in different colors. We observe that the curve for the shortest $\tau_F$ in \cref{fig:tauF_selection}(a) still lies below the continuous reference $S_\text{med}^\text{cont}$ because $\tau_F$ is too small.

For $\tau_F\gtrsim\tau_{\rm esc}$, candidates with $|s-\hat s|=1$ are rarely accepted, and $\hat s$ advances mainly through transitions accepted immediately, when $|s-\hat s|\ge2$. Because excursions of two states against the tilt are much rarer than along it, this suppresses uphill transitions more strongly. The log-ratio of the rates, $\ln(W_{i+1\,i}/W_{i\,i+1})$, is therefore inflated, and the medium entropy exceeds the continuous reference. This explains the behavior of $S_{\rm med}$ for the largest $\tau_F$ [\cref{fig:tauF_selection}(a)]. A filter time that adequately reproduces the medium entropy $S_{\rm med}$ should therefore lie in a window between these two limits,
\begin{equation}\label{eq:scale_separation}
    \tau_{\rm rel}<\tau_F<\tau_{\rm esc}\,.
\end{equation}
In the regime $\tau_{\rm rel}\lesssim \tau_{\rm esc}$ we focus on here, the window in \cref{eq:scale_separation} is quite small. Consequently, the medium entropy is particularly sensitive to the choice of the mean filter time $\tau_F$, which must therefore be calibrated to obtain satisfactory results.

To interpolate between $\tau_{\rm rel}$ and $\tau_{\rm esc}$, we heuristically parametrize the filter time by making the ansatz
\begin{equation}\label{eq:filter_time_scale}
    \tau_F = A\,\tau_{\rm rel}\left(\frac{\tau_{\rm esc}}{\kappa_C\,\tau_{\rm rel}}\right)^{p}\,,
\end{equation}
where $A$ and $\kappa_C$ are dimensionless constants. We assume for simplicity that $A$ and $\kappa_C$ are independent of $U_0$ and
$\alpha$ for a fixed number of wells. All
dependence of the filter time on the barrier height and the tilt is then carried by
the time scales $\tau_{\rm rel}$ and $\tau_{\rm esc}$ and by the
exponent $p$, which may depend on both $\alpha$ and $U_0$. We show below that this assumption is indeed satisfied. The exponent $p$ determines where $\tau_F$ lies within the window of \cref{eq:scale_separation}. For $p\to0$, $\tau_F$ is proportional to $\tau_{\rm rel}$ and does not depend on $\tau_{\rm esc}$. For $p\to1$, it is proportional to $\tau_{\rm esc}$. Intermediate values of $p$ place the calibrated filter time between these two ends.

For each pair $(\alpha,U_0)$ and each trial $\tau_F$, we build the filtered rates from \cref{eq:rates}, integrate \cref{eq:medium_entropy_rate_discrete}, and compute the long-time mismatch with the continuous heat,
\begin{equation}
\label{eq:tauF_criterion}
    \Delta(\tau_F)=
    \overline{
        S_{\rm med}^{F}(t)/k_{\rm B}
        -\beta\langle Q(t)\rangle
    },
\end{equation}
where the overline denotes a time average over the plateau, taken as the final $30\,\%$ of each run (\cref{app:parameters}). \Cref{fig:tauF_selection}(b) shows that $\Delta$ is negative for short filter times, because the filter still records recrossings, and grows with $\tau_F$ until it changes sign. The calibrated filter time $\tau_F^\ast(\alpha,U_0)$ is its root, $\Delta(\tau_F^\ast)=0$, which is unique in all cases studied (\cref{app:parameters}).

A single such calibration fixes only the ratio $\tau_F^\ast/\tau_{\rm rel}$ and cannot separate $A$, $\kappa_C$, and $p$. We therefore repeat the calibration over a family of $(\alpha,U_0)$ pairs. In the logarithmic variables $x\equiv\ln(\tau_{\rm esc}/\tau_{\rm rel})$ and $y\equiv\ln(\tau_F^\ast/\tau_{\rm rel})$, \cref{eq:filter_time_scale} becomes the straight line
\begin{equation}\label{eq:pivot}
    y=\ln A + p\big(x-\ln\kappa_C\big),
\end{equation}
with slope $p$. If $p$ does not depend on $U_0$, the points calibrated at fixed $\alpha$ thus lie on one line. If, in addition, $A$ and $\kappa_C$ do not depend on $\alpha$, the lines for different tilts pass through the common point $(\ln\kappa_C,\ln A)$, because the term proportional to $p$ vanishes at $x=\ln\kappa_C$. For the $(\alpha,U_0)$ pairs used here, the time-scale ratio $\tau_{\rm esc}/\tau_{\rm rel}$, which defines the windows size in \cref{eq:scale_separation}, is in the range $6\lesssim\tau_{\rm esc}/\tau_{\rm rel}\lesssim600$.

\begin{figure}
    \centering
    \includegraphics[width=\columnwidth]{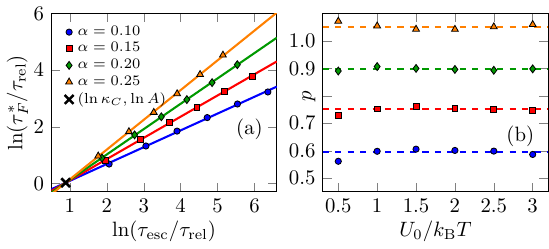}
    \caption{Dependence of the calibrated filter time on the barrier height,
    confined system with $N=4$. (a) Calibrated filter times in the $(x,y)$ plane,
    $x=\ln(\tau_{\rm esc}/\tau_{\rm rel})$, $y=\ln(\tau_F^\ast/\tau_{\rm rel})$, for
    $U_0/k_{\rm B}T=0.5$, $1$, $1.5$, $2$, $2.5$ and $3$ and $\alpha=0.10$, $0.15$, $0.20$ and $0.25$ (markers). The lines
    are \cref{eq:pivot} with a common $A$ and $\kappa_C$ and one exponent $p(\alpha)$
    per tilt; they all pass through the point $(\ln\kappa_C,\ln A)$ (cross).
    (b) Exponent obtained from each calibrated point by solving
    \cref{eq:filter_time_scale} for $p$, as a function of $U_0$. Dashed lines:
    fitted $p(\alpha)$.
    All $24$ calibrated points
    enter the fit.}
    \label{fig:p_vs_U0}
\end{figure}

For $N=4$, the calibrated points at each tilt lie close to a straight line, and the lines for the four tilts meet at a single point [\cref{fig:p_vs_U0}(a)]. We therefore fit \cref{eq:pivot} with a common $A$ and $\kappa_C$ and one exponent per tilt. To test the assumption that $p$ does not depend on $U_0$, we solve \cref{eq:filter_time_scale} for $p$ at each calibrated point, using the fitted $A$ and $\kappa_C$. The resulting exponents stay close to the fitted value for all barrier heights and deviate most at the lowest barrier, $U_0=0.5\,k_{\rm B}T$ [\cref{fig:p_vs_U0}(b)]. The exponent thus depends on the tilt $\alpha$, but is practically independent of the barrier height, $p\simeq p(\alpha)$.

\subsection{Behavior at the calibrated filter time}\label{sec:filtered_results}

We now set $\tau_F=\tau_F^\ast$ and keep the parameters of \cref{sec:breakdown}, to compare the results from the Poisson filter directly with those of direct counting.

\begin{figure}
    \centering
    \includegraphics[width=\columnwidth]
    {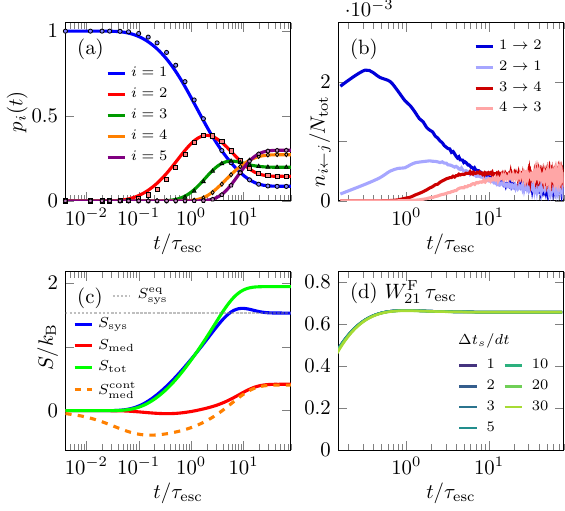}
    \caption{Poisson filter at the calibrated time $\tau_F\simeq\tau_F^\ast$,
    with panels as in \cref{fig:populations}. (a) Probabilities from the
    continuous model (solid) and committed-label probabilities (markers).
    (b) Committed transition counts per trajectory between states 1 and 2
    (blue) and between states 3 and 4 (red). (c) System, medium and total
    entropies. (d) Filtered rate $W^{\rm F}_{21}$
    for several $\Delta t_s/dt$. Parameters: $U_0=0.5\,k_{\rm B}T$,
    $\alpha=0.1$, $N=4$, and $\Delta t_s=10\,dt= 0.03\tau_{\rm rel}$ in (a)--(c).}
    \label{fig:filtered_pop_entropies}
\end{figure}

The filtered probabilities agree with the continuous ones, apart from a small lag at early times [\cref{fig:filtered_pop_entropies}(a)]. \Cref{fig:filtered_pop_entropies}(b) shows that the transition counts become four to five times lower overall, compared with direct counting [see \cref{fig:populations}(b)], and more asymmetric in the transient. This asymmetry was hidden in direct counting, because it was dominated by symmetric recrossing events. The Poisson filter removed most of them, so the ratio of the counts now gives a more faithful measure of the irreversibility of the process.

The impact of the Poisson filter on the thermodynamic observables is shown in \cref{fig:filtered_pop_entropies}(c). It shows how the system entropy $S_{\rm sys}$, determined by the committed-label probabilities $p^F_i$, again converges to the equilibrium value $S^{\rm eq}_{\rm sys}$. However, because the count asymmetry is now resolved by the Poisson filter, the total entropy production $S^F_{\rm tot}$ is no longer small, but reaches $1.9\,k_{\rm B}$, compared with $0.33\,k_{\rm B}$ for direct counting. Figure~\ref{fig:filtered_pop_entropies}(d) shows that the filtered rates $W^F_{ij}$ are largely independent of the observation interval $\Delta t_s$, in contrast to direct counting, where they grow without bound when $\Delta t_s$ becomes small. As anticipated, the Poisson filter thus recovers the irreversibility, which was hidden in direct counting by large numbers of recrossing events.

\begin{figure}
    \centering
    \includegraphics[width=0.85\columnwidth]
    {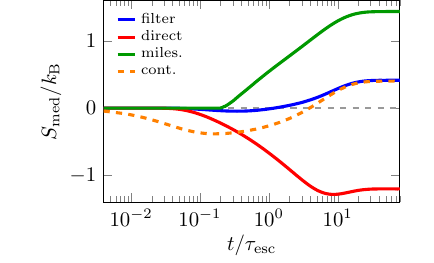}
    \caption{Medium entropy $S_{\rm med}(t)$ during the relaxation for direct
    counting (red solid), the Poisson filter at $\tau_F\simeq\tau_F^\ast$ (blue solid) and
    milestoning (green solid), compared with the continuous reference $\beta\langle Q\rangle$ of \cref{eq:heat_cont}
    (orange dashed). The gray dashed line marks zero.
    Parameters: $U_0=0.5\,k_{\rm B}T$, $\alpha=0.1$, $N=4$.}
    \label{fig:medium_entropy_comparison}
\end{figure}

\Cref{fig:medium_entropy_comparison} shows the medium entropies $S_{\rm med}$ obtained from the different coarse-graining schemes as functions of time. At long times, the filtered medium entropy $S^F_{\rm med}$ reaches the plateau of the continuous heat, which we imposed by the calibration of $\tau_F$; see \cref{eq:tauF_criterion}. The early transient, which the calibration does not use, is reproduced qualitatively: the filtered curve becomes negative, but its minimum is shallower. By \cref{eq:heat_split}, the negative excursion shows that the filtered rates deviate transiently from local detailed balance. The initial difference in depth between $S^F_{\rm med}$ and $S^{\rm cont}_{\rm med}$ occurs because $S^F_{\rm med}$ changes only through the currents $J^F_{ij}$ between wells. Consequently, the heat absorbed within the first well, before any particle has crossed a boundary, leaves no trace in $S^F_{\rm med}$.

The milestoned medium entropy $S_{\rm med}^M$ increases monotonically and reaches a large plateau, and thus misses the negative excursion entirely. The reason is that in the early transient, the milestoned transition rates overestimate the count asymmetry, so each net forward transition adds more medium entropy than local detailed balance would allow, and this excess remains at large times. Milestoning thus deviates from local detailed balance in the direction opposite to that required by the negative second line of \cref{eq:heat_split}: its plateau, $S^{\rm M}_{\rm med}/k_{\rm B}\approx1.4$, lies above the value $0.92$ obtained from rates that obey local detailed balance with the free energies $F_i$ of \cref{sec:coarsegraining}, whereas $\beta\langle Q\rangle\approx0.40$ lies below it.

\subsection{Size dependence and the periodic limit}\label{sec:benchmark}
For the calibration of $\tau_F$ in \cref{sec:choosing_tauF}, we used a single system size, with $N=4$, i.e., five wells. In this section, we study the dependence of $\tau^*_F$ on $N$. The result can depend on $N$, because the early transient due to the initial condition contributes a part of the released heat that does not grow with $N$, while the heat released down the tilt does. To measure this dependence, we repeat the calibration for $N=6$, $8$, $10$, and $20$, and finally for a washboard with periodic boundary conditions and no walls, which is thus close to the infinite system $N\to\infty$.

With periodic boundary conditions, the tilt sustains a probability current with mean velocity $v$, so the system reaches a nonequilibrium steady state (NESS) instead of equilibrium. In this NESS the medium entropy production rate is known exactly as $\dot S_{\rm med}^{\rm exact}=k_{\rm B}\beta f v$~\cite{speck2007distribution}, where $v$ is obtained from the stationary Fokker-Planck equation~\cite{risken_fokkerplanck_1996}. For the periodic system, we replace {$S_{\rm med}^{\rm cont}$} by {$\dot S_{\rm med}^{\rm exact}$} as the calibration target so \cref{eq:tauF_criterion} becomes
\begin{equation}\label{eq:tauF_criterion_ring}
    \Delta_{\rm per}(\tau_F)=
    \overline{\dot S_{\rm med}^{F}(t)}/k_{\rm B}
    -\beta f v\,.
\end{equation}
Altogether, we performed the calibration for six system sizes $N=4,6,8,10,20,\infty$, for the same $24$ pairs $(\alpha,U_0)$ as shown for $N=4$ in \cref{fig:p_vs_U0}. All calibrations thus probe the same ratios $\tau_{\rm esc}/\tau_{\rm rel}$ (\cref{app:parameters}), and differences between them should only reflect the system size.

\begin{figure}
    \centering
    \includegraphics[width=\columnwidth]{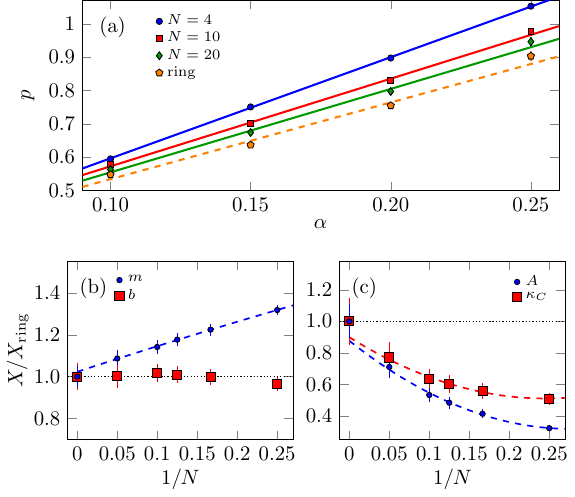}
    \caption{(a) Exponent $p(\alpha)$ of \cref{eq:filter_time_scale} for confined
    systems with $N=4$, $10$ and $20$, and for the ring.
    Lines are fits to $p=m\alpha+b$ (dashed for the ring).
    (b, c) Parameters of \cref{eq:filter_time_scale} versus $1/N$:
    (b) $m$ and $b$; (c) $A$ and $\kappa_C$. Each parameter $X$ is
    normalized by its own value on the ring, shown at $1/N=0$
    and by the dotted line. The dashed lines in (b) and (c) extrapolate the five
    confined values of $m$, $A$, and $\kappa_C$ to $1/N=0$. Error bars indicate fit
    uncertainties.
    }
    \label{fig:p_vs_alpha}
\end{figure}

In every system, we find that the lines of \cref{eq:pivot} again share a common point. \Cref{fig:p_vs_alpha}(a) shows that the exponent $p$ grows linearly with the tilt $\alpha$, so $p(\alpha)=m\alpha+b$. As $N$ grows, $p$ decreases toward the infinite system value attained on a periodic ring. \Cref{fig:p_vs_alpha}(b) shows that this decrease enters mainly through the slope $m$, which varies with $N$, whereas $b$ depends only weakly on $N$.

A quadratic extrapolation in $1/N$ of the five confined systems to $1/N\to0$ gives
\begin{align}
    m_\infty&=2.36\pm0.19\,,\\
    b_\infty&= 0.301\pm0.032\,,
\end{align}
which agree with the periodic-ring values, $m_{\rm ring}=2.30\pm0.11$ and $b_{\rm ring}=0.304\pm0.019$, within the standard error, as they should.

\Cref{fig:p_vs_alpha}(c) shows that the constants $A$ and $\kappa_C$ also grow with $N$. Their extrapolations to $1/N\to0$, $A=2.8\pm0.4$ and $\kappa_C=4.3\pm0.9$ are again consistent with the ring values, $3.2\pm0.3$ and $4.8\pm0.7$, within their errors.

\section{Discussion and conclusions}
\label{sec:discussion}
\label{sec:conclusions}

We have studied how spatial coarse graining affects the dynamics and thermodynamics of an overdamped Brownian particle in a tilted multi-well potential. We coarse grained the continuous system to a discrete one using three rules for counting transitions: direct counting, milestoning, and the Poisson filter. Direct counting reproduces the continuous probabilities exactly, because its label is the region occupied by the particle [\cref{fig:populations}(a)]. The Poisson filter reproduces them up to a small lag at early times [\cref{fig:filtered_pop_entropies}(a)]. By contrast, the medium entropies of the three rules differ, even in sign (\cref{fig:medium_entropy_comparison}).

The reason is that probabilities $p_i$ and entropy production depend on different properties of the transition counts. The probabilities depend only on the net flow of probability, that is, on the difference between the forward and backward counts, while the medium entropy $S_\text{med}$ depends also on their ratio through the log-ratio of the counts, $\ln(n_{j\gets i}/n_{i\gets j})$ in \cref{eq:naive_decomp}. We showed that rapid ``recrossings'' near a barrier top add nearly equal numbers $n_{j\gets i}\approx n_{i\gets j}$ of transitions in both directions, leaving the net flow unchanged but driving the log-ratio of transition numbers toward zero, thus hiding the irreversibility of the process.

This recrossing problem is not restricted to low barriers. An overdamped diffusing particle that crosses a dividing surface recrosses it infinitely often within arbitrarily short times~\cite{singer2005brownian}. The counts of direct counting therefore grow as $\Delta t_s^{-1/2}$ even when transitions between wells are rare, and $\dot S_{\rm tot}$ vanishes as $\sqrt{\Delta t_s}$, irrespective of the true dissipation [\cref{eq:direct_counts,eq:Stot_direct}]. With inertia, the counts stay finite under continuous observation, but they coincide with \cref{eq:direct_counts} at $\Delta t_s=2m/\gamma$~\cite{singer2005brownian} and thus depend on the particle mass, which plays no role in the overdamped dynamics between wells.

The Poisson filter we introduced here removes most of these recrossings without changing the states. Because the rejected events contribute almost equally to both directions, removing them restores the asymmetry of the counts and hence the irreversibility of the relaxation process. However, removing the recrossings is not sufficient. Rates that obey local detailed balance miss the energy stored within the wells, so the coarse-grained rates must deviate from local detailed balance during transients (\cref{sec:coarsegraining}). Such deviations occur because all three coarse-graining rules discard the exact particle position for a discrete label. 

The filter time balances two errors (\cref{sec:choosing_tauF}): too short a filter time leaves some of the recrossings, and too long a filter time inflates the log-ratio of the counts. Calibrated against the continuous heat at long times, the filter reproduces the long-time plateau and the early transient qualitatively, albeit with a shallower minimum, see \cref{fig:medium_entropy_comparison}. This is because the heat $\langle Q(t)\rangle$ absorbed within the first well, before any particle has crossed a boundary, leaves no trace in $S^F_{\rm med}$. Milestoning also ignores the recrossings, but with the time-local rates of \cref{eq:rates} it overestimates the count asymmetry in the transient. For the example case, its plateau therefore lies well above that of the continuous heat, and even above the value for transition rates that obey local detailed balance (\cref{fig:medium_entropy_comparison}). This does not contradict Refs.~\cite{hartich2021emergent,hartich2023violation,schwarz2026milestoning}, where milestoning combined with semi-Markov waiting times was shown to reproduce the dissipation of nonequilibrium steady states.

The calibrated filter time is set by the two time scales of the problem, $\tau_F^\ast=A\,\tau_{\rm rel}\,[\tau_{\rm esc}/(\kappa_C\tau_{\rm rel})]^{p(\alpha)}$, with an exponent that grows linearly with the tilt and depends only weakly on the barrier height (\cref{fig:p_vs_U0,fig:p_vs_alpha}). As the tilt grows, $\tau_F^\ast$ moves from $\tau_{\rm rel}$ toward $\tau_{\rm esc}$. The parameters depend on the number of wells, which we attribute to the $N$-independent contribution of the walls and the initial condition to the heat (\cref{sec:benchmark}). The extrapolations to $1/N\to0$ reproduce the ring values of all four parameters. Calibrating against the heat of a transient relaxation and against the exact dissipation of a driven steady state thus gives the same law for $\tau_F^\ast$.

The linear law for $p(\alpha)$ we obtained in \cref{sec:filter_rule} for the time scale window $6\lesssim\tau_{\rm esc}/\tau_{\rm rel}\lesssim600$ has not been tested beyond this range. It remains open how the $\tau_F^*$ behaves when the window of \cref{eq:scale_separation} closes, i.e., $\tau_{\rm esc}\to\tau_{\rm rel}$. Furthermore, in the approach presented here, the calibration of the filter time requires the continuous heat, which is available in simulations but not necessarily in experiments or when only part of the system is observed. In such cases, the law for $\tau_F^\ast$ gives the filter time from $\tau_{\rm rel}$ and $\tau_{\rm esc}$ alone, provided $A$, $\kappa_C$, and $p(\alpha)$ are either known or can be estimated from the available data.

Our study was restricted to one-dimensional overdamped dynamics. In higher dimensions, the rule must be adapted. When a state has more than two neighbors, the update for a particle that has moved two or more states away is no longer unique, because several paths connect the two states. The relaxation within a well may also depend on the direction from which the particle entered. Each pair of neighboring states may then need its own filter time, $\tau_F^{(i\gets j)}$, and it remains to be tested whether filtering preserves the entropy production of cycles of states. The definition of the states themselves then becomes part of the same problem~\cite{schutte2011markov}.

In conclusion, for the same coarse-grained states, the heat obtained for a relaxation process can differ even in sign, depending on how the transitions between the states are counted. A Poisson filter, which records a crossing only after the particle has stayed in the new state for a random time, restores the asymmetry of the counts by cutting out recrossings and gives rates that are largely independent of the observation interval. Reproducing the heat of transients requires, in addition, rates that deviate from local detailed balance while the wells relax. The calibrated filter captures this effect qualitatively, with a filter time set by the intrawell relaxation and escape times.

Finally, we expect the relevance of recrossings in coarse graining to extend beyond thermodynamics, to other quantities that are sensitive to the difference between forward and backward transition rates and thus the directionality of transitions.

\section*{Acknowledgments}
DR thanks Deepak Gupta for discussions regarding first-passage times.
\section*{Data availability}
There are no publicly available research data or software supporting this manuscript. Requests for further information
or data should be sent directly to the authors.

\appendix
\crefalias{section}{appendix}
\section{Full definition of the potential}
\label{app:potential}
The energy landscape summarized in \cref{sec:model} is
\begin{equation}\label{eq:potential}
U(x) =
\begin{cases}
U_w(x), & |x| \le L/2 \,,\\
U_b(x), & |x| > L/2\, ,
\end{cases}
\end{equation}
where $U_w$ is the tilted cosine of \cref{eq:uw} and the walls are given by
\begin{equation}\label{eq:ub}
    U_b(x) = \frac{k}{2}(x - x_b)^2 - f(x - x_b) + U_w(x_b)\,,
\end{equation}
with $x_b=\tfrac{L}{2}\operatorname{sgn}(x)$ the boundaries of the central region.
We choose $\phi=\tfrac{\pi}{2}\,[1+(-1)^N]$, that is, $\phi=\pi$ for even $N$ and $\phi=0$ for odd $N$, so that both ends of the central region lie at the bottom of a well of the untilted cosine. The extrema are then
\begin{equation}\label{eq:minima_maxima}
    \begin{aligned}
    M_i &= -\frac{L}{2} + \Big(i-\frac{1}{2}\Big)\lambda - \frac{\lambda}{2\pi}\arcsin\alpha, \\
    m_i &= -\frac{L}{2} + (i-1)\,\lambda + \frac{\lambda}{2\pi}\arcsin\alpha,
    \end{aligned}
\end{equation}
for $i=1,\ldots,N$. The last minimum lies inside the right wall, at $m_{N+1}=L/2+f/k$. Because $U_w'(\pm L/2)=-f$, the walls of \cref{eq:ub} join the washboard with continuous $U$ and $U'$. The wall stiffness is fixed to $k=2U_0(2\pi/\lambda)^2$, twice the maximum curvature of the washboard.

\section{Simulation parameters}
\label{app:parameters}
All simulations use Euler-Maruyama integration of \cref{eq:overdamped_dynamics} in reduced
units, $k_{\rm B}T=D=\gamma=L=1$. The central region contains $N$ periods, so $\lambda=L/N$. The period does not affect the comparison between systems. With $f=2\pi\alpha U_0/\lambda$, the washboard $U_w/k_{\rm B}T$ depends on $x$ only through $x/\lambda$, so $\tau_{\rm rel}$ and $\tau_{\rm esc}$ both scale as $\lambda^2$, and their ratio depends only on $(\alpha,U_0)$. The confined simulations start from $P(x,0)=\delta(x-m_1)$ and use the wall stiffness of \cref{app:potential}. The example case of \cref{sec:breakdown,sec:filter_rule} is the point $U_0=0.5\,k_{\rm B}T$, $\alpha=0.1$ of the system with $N=4$, with observation interval $\Delta t_s=10\,dt\approx0.03\,\tau_{\rm rel}$ and calibrated filter time $\tau_F^\ast\approx0.25\,\tau_{\rm esc}$. It is used in \cref{fig:washboard_trayectories_and_counting,fig:populations,fig:tauF_selection,fig:filtered_pop_entropies,fig:medium_entropy_comparison}. Only the direct-counting transition counts, and the quantities that depend on their ratios, depend on $\Delta t_s$ [\cref{eq:direct_counts}]. For this case, the Poisson filter, milestoning and the continuous reference use $5\times10^6$ trajectories, and direct counting uses $2\times10^5$.

\Cref{tab:grid_params} summarizes the parameters of all simulations, including the example case. For the confined systems, the time step scales as $dt=10^{-5}(4/N)^2$, so that $dt/\tau_{\rm esc}$ is the same for all $N$. For $N=6$, $8$, $10$, and $20$, the duration of each run is chosen from the exact Fokker-Planck propagation from $x_0=m_1$. At the start of the averaging window, the probabilities of all states then differ from their equilibrium values by less than $10^{-3}$. On the ring, each run lasts twenty times the mean time to advance by one well. For the confined systems, three trial filter times per pair, $0.9$, $1.0$, and $1.1$ times an estimate of $\tau_F^\ast$, span the root of $\Delta$; the example case uses six. On the ring, three trial filter times are placed within a factor of at most $1.4$ around an estimate of $\tau_F^\ast$, obtained from preliminary runs with $10^5$ trajectories. In all cases, $\Delta$ crosses zero once within the scanned range, and $\tau_F^\ast$ is the zero of an interpolation of $\Delta$. A pair of states enters \cref{eq:medium_entropy_rate_discrete} only if transitions in both directions were recorded. For the example case, replacing missing counts by $0.5$ or $1$, instead of leaving the pair out, changes $\tau_F^\ast$ by less than $0.02\,\%$. In all systems, the two halves of the ensemble are analyzed separately, which gives an uncertainty of $\tau_F^\ast$ between $0.002\,\%$ and $2.2\,\%$.

\begin{table}[t]
\caption{Simulation parameters. $t_f$ is the duration of a run, and the averaging window is the final fraction of it entering the time averages of \cref{eq:tauF_criterion,eq:tauF_criterion_ring}. Durations vary across the
$(\alpha,U_0)$ pairs of each system; the ranges are given in units of
$\tau_{\rm esc}$. The number of trajectories refers to the calibration runs of the Poisson filter. All systems use the same $24$ pairs $(\alpha,U_0)$ and an averaging window of $30\,\%$.}
\label{tab:grid_params}
\begin{ruledtabular}
\begin{tabular}{lccccc}
 & wells & $dt$ & \begin{tabular}{@{}c@{}}trajectories\\($\times10^{6}$)\end{tabular} & $t_f/\tau_{\rm esc}$ & \begin{tabular}{@{}c@{}}$\tau_F$ values\\per pair\end{tabular}\\
\hline
$N=4$       & $5$       & $10^{-5}$                & $0.5$--$10$ & $49$--$118$       & $3$--$6$\\
$N=6$  & $7$  & $4.4\times10^{-6}$  & $1$    & $50$--$133$  & $3$\\
$N=8$  & $9$  & $2.5\times10^{-6}$  & $1$    & $59$--$214$  & $3$\\
$N=10$      & $11$      & $1.6\times10^{-6}$       & $0.5$--$5$  & $69$--$285$       & $3$\\
$N=20$      & $21$      & $4\times10^{-7}$         & $1$         & $113$--$726$      & $3$\\
ring        & $6$       & $10^{-5}$                & $1$         & $39$--$179$       & $3$\\
\end{tabular}
\end{ruledtabular}
\end{table}

\section{Self-consistency of the transition rules with the discrete master equation}
\label{app:master_equation_proof}
The argument below uses only two properties shared by all three rules: the rates have the common form of \cref{eq:rates}, and the label of a trajectory changes only through a recorded transition. Inserting these rates into the right-hand side of \cref{eq:master_equation}, with $p_i(t_{n-1})=n_i(t_{n-1})/N_{\rm tot}$, gives
\begin{equation}
\begin{aligned}
    &\sum_{j\neq i} \left[ W_{ij}(t_n) p_j(t_{n-1}) - W_{ji}(t_n) p_i(t_{n-1}) \right] \\
    &\quad = \frac{1}{N_{\rm tot}\Delta t_s} \sum_{j\neq i} \left[ n_{i\gets j}(t_n) - n_{j\gets i}(t_n) \right] \\
    &\quad = \frac{n_{i}(t_n) - n_{i}(t_{n-1})}{N_{\rm tot}\Delta t_s}
    = \frac{p_i(t_n)-p_i(t_{n-1})}{\Delta t_s}\,.
\end{aligned}
\end{equation}
The second equality expresses the conservation of trajectories: the net number of transitions into state $i$ equals the change in the number of trajectories in $i$. The probabilities of each rule therefore satisfy the master equation exactly as a finite difference in time, and \cref{eq:master_equation} is recovered for $\Delta t_s\to0$.

This property is weaker than agreement with the continuous dynamics. It guarantees that each rule is consistent with its own probabilities, not that these probabilities equal the continuous region probabilities $p_i^{\rm cont}$.

\section{Medium entropy rate decomposition}
\label{app:medium_entropy_with_counting}
As in \cref{app:master_equation_proof}, the derivation below uses only the common form of the rates [\cref{eq:rates}], so it holds for every rule, each evaluated with its own counts. Inserting these rates into the logarithm of \cref{eq:medium_entropy_rate_discrete} gives
\begin{equation}\label{eq:app:log_splitting}
    \ln\!\frac{W_{ij}}{W_{ji}} = \ln\!\frac{n_{i\gets j}}{n_{j\gets i}} + \ln\!\frac{n_i}{n_j}\,,
\end{equation}
where we omit the time arguments. The first term compares the numbers of transitions in the two directions, and the second compares the probabilities of the two states. Summing over pairs of neighboring states, $i>j$, gives
\begin{equation}
\begin{aligned}
    \dot S_{\rm med} &= \frac{k_{\rm B}}{N_{\rm tot}\Delta t_s} \Bigg[ \sum_{i>j}\left(n_{j \gets i}-n_{i \gets j}\right) \ln\!\frac{n_{j \gets i}}{n_{i \gets j}} \\
    &\quad + \sum_{i>j}\left(n_{i \gets j}-n_{j \gets i}\right) \ln\!\frac{n_{i}}{n_{j}} \Bigg] \,.
\end{aligned}
\end{equation}
In the second term, each state $i$ collects the net number of transitions into it, which equals the change in the number of trajectories in it (as in \cref{app:master_equation_proof}). The second term therefore becomes
\begin{equation}
\begin{aligned}
    &\frac{k_{\rm B}}{N_{\rm tot}\Delta t_s} \sum_i \left[ n_{i}(t_{n})-n_{i}(t_{n-1})\right] \ln n_i(t_{n-1}) \\
    &\quad \approx k_{\rm B}\sum_i \dot{p}_i \ln p_i = -\dot S_{\rm sys} \,,
\end{aligned}
\end{equation}
that is, $-\dot S_{\rm sys}$ up to corrections of order $\Delta t_s$. The first term is the total entropy production rate obtained from the counts. It is non-negative, because $(x-y)\ln(x/y)\ge0$ for $x,y>0$.
This proves \cref{eq:naive_decomp}.

\bibliographystyle{apsrev4-2}
\bibliography{references}

\end{document}